\documentclass[runningheads,orivec]{llncs}
\usepackage[T1]{fontenc}
\usepackage{amsmath,amssymb}
\usepackage{graphicx}
\usepackage{tikz}
\usepackage{booktabs,tabularx,array,multirow}
\usepackage{xcolor}
\usepackage{algorithm}
\usepackage[noend]{algpseudocode}
\usepackage{pifont}
\usepackage{placeins}
\usepackage{cite}
\usepackage{xurl}
\usepackage[hidelinks]{hyperref}

\newcommand{\method}{ReformMatch}

\newcolumntype{Y}{>{\raggedright\arraybackslash}X}
\title{ReformMatch: Finding Affine Mappings and Verifying Equivalence of LP and MILP Formulations}
\titlerunning{ReformMatch for LP and MILP Equivalence}
\author{Thanh Xuan Nguyen \and Cuong Manh Nguyen \and Son Thai Nguyen \and
  Hoang Trong Nguyen \and Tuyen Van Kieu \and Khanh Van To}
  \authorrunning{T. X. Nguyen et al.}
  \institute{VNU University of Engineering and Technology, Hanoi, Vietnam}

\newcommand{\artifactstatement}{%
    \footnote{The code, benchmark inputs, and recorded results are available at \url{https://github.com/kieuvantuyen01/ReformMatch}. The repository includes commands to replay the controlled and supplied-map certificates.}%
}
\newcommand{\reformmatchcredits}{%
    \par\nopagebreak
    \begin{credits}
    \subsubsection{Acknowledgements.}
    This work received no external funding.
    \nopagebreak
    \subsubsection{Disclosure of Interests.}
    The authors have no competing interests to declare that are relevant to the content of this article.
    \end{credits}
}
\begin{document}
\maketitle

\begin{abstract}
Two optimization models can share an optimum yet admit different decisions. They can also express the same decision using different variables. \method{} finds affine mappings between linear and mixed-integer linear programs by matching constraints and variable bounds. It checks whether each mapping covers exactly the reference feasible set and preserves objective values up to a positive scale and a shift. A separate checker verifies the certificates using rational arithmetic. Without auxiliary variable annotations, \method{} certified 87 of 120 controlled reformulations, compared with 34 for SOVER and 27 for Index, which omits structural matching. The largest gains came from changes of units and decisions split across variables. On EquivaFormulation, matching added two pairs over Index with original names and five after renaming. Of 48 supplied Bench4Opt mappings, \method{} confirmed 21 and refuted 27. Nine refutations revealed modeling errors and 18 involved differences consistent with rounding.
\end{abstract}

\section{Introduction}

When a language model formulates an optimization problem, it may split a single decision across several variables~\cite{astorga2025autoformulation}. To evaluate the generated model, we first need to identify which combination of variables represents the original decision. We can then ask whether both formulations allow the same decisions and assign them consistent objective values. For example, a production planner may need a second feasible schedule when the preferred one becomes impractical. A formulation that gives the correct optimum may still rule out this alternative.

\begin{figure}[!htb]
\centering
\includegraphics[width=\linewidth]{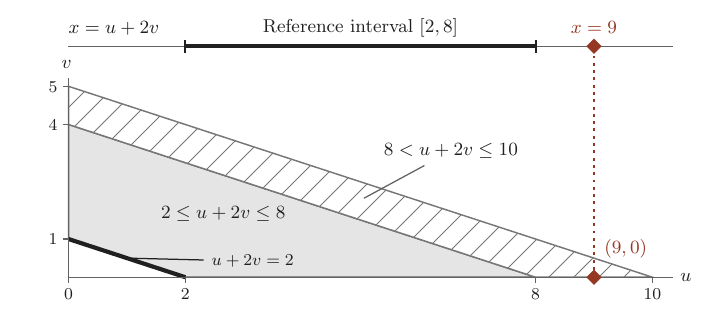}
\caption{Under $x=u+2v$, relaxing the bound on $t$ adds the hatched region. The minimum remains on the black edge, but $(u,v,t)=(9,0,9)$ now maps outside $[2,8]$.}
\label{fig:overview}
\end{figure}

Consider a reference model that minimizes $3x$ over $2\le x\le8$. A candidate minimizes $6u+12v+5$ subject to $u,v\ge0$ and $2\le u+2v\le t\le B$. All variables are continuous. For $B=8$, the expression $u+2v$ spans exactly the reference interval. Increasing $B$ to 10 leaves the candidate minimum at 17 but allows a decision corresponding to $x=9$ (Fig.~\ref{fig:overview}).

This point rules out $x=u+2v$. Yet $x=3(u+2v)/4+1/2$ still covers $[2,8]$ exactly and satisfies $f_R=3f_C/8-3/8$ throughout the enlarged region.

The example illustrates why finding a mapping and checking an intended mapping are distinct tasks. \method{} uses constraints to discover weighted sums such as $u+2v$, even when an equality relates two expressions for the same quantity. It checks each proposal on the original models and produces independently verifiable evidence. We evaluate discovery and verification separately on controlled reformulations, a published benchmark and models generated from problem descriptions.

\section{Background and Related Work}

\subsection{Equivalence of Optimization Formulations}

Let $F_R$ and $F_C$ be the feasible sets of a reference and a candidate linear program (LP) or mixed-integer linear program (MILP) with rational coefficients. Write both objectives $f_R,f_C$ in minimization form. A rational affine mapping $M(y)=Ay+d$ establishes equivalence when
\begin{equation}
 M(F_C)=F_R,\qquad
 \exists\,a\in\mathbb Q_{>0},\ b\in\mathbb Q\quad
 f_R(M(y))=a f_C(y)+b\quad \forall\,y\in F_C .
 \label{eq:contract}
\end{equation}
Every feasible candidate point must map to a feasible reference point, and every feasible reference point must have at least one feasible preimage~\cite{liberti2009reformulations}. Several candidate points may represent the same decision. The objective condition scales every difference in value by $a$, preserving ratios of differences whenever defined. Objective order alone is weaker. For example, $(0,1,2)$ and $(0,1,4)$ rank three decisions identically, yet no single affine transformation relates their values.

\subsection{Existing Approaches to Equivalence Checking}

EquivaMap~\cite{zhai2025equivamap} uses a large language model (LLM) to propose mappings and tests them at the optimum. SOVER~\cite{bhattacharyya2026sover} checks feasibility and objective order under a proposed mapping. ORSMT~\cite{zhang2026orsmt} identifies corresponding variable families from names, indices and variable types. ORGEval~\cite{wang2025orgeval} compares graph representations of the formulations. When several variables jointly represent a single decision, the relevant correspondence may be visible only in the constraints.

Other approaches evaluate reformulations through proofs for parameterized families~\cite{robbins2026flare} or through solution reconstruction in large MILPs~\cite{bai2026rpx}. ModelEquivBench~\cite{zhu2026modelequivbench} searches a finite family of mappings and uses positive affine transformations to certify objective order. \method{} uses the structure of linear constraints to construct weighted sums and checks both conditions in Eq.~\eqref{eq:contract} for the same mapping. Following work on exact MILP verification~\cite{cheung2017vipr,eifler2023exact}, we separate the search for a proof from the arithmetic needed to check it.

\section{ReformMatch}
\subsection{Mapping Discovery}

The bounds in Fig.~\ref{fig:overview} suggest how to find a mapping. Eliminating the auxiliary variable $t$ exposes $2\le u+2v\le B$. At $B=8$, matching the endpoints suggests $x=u+2v$. Substituting this expression into the reference bounds reproduces both candidate inequalities after elimination. The verifier still checks the original constraints involving $t$.

More generally, we collect bounds on a linear expression $v^\top y$ from parallel constraint rows and variable bounds. Suppose $x_i$ lies in $[l_i,u_i]$ and $v^\top y$ lies in $[L,U]$, with both intervals of positive width. Matching their endpoints in either order gives
\[
 x_i=\alpha v^\top y+d_i,\qquad
 |\alpha|=\frac{u_i-l_i}{U-L},\qquad
 d_i=\begin{cases}l_i-\alpha L & \alpha>0,\\ u_i-\alpha L & \alpha<0.\end{cases}
\]
These bounds need not be tight, so endpoint matching can miss valid mappings. We retain expressions with at most three nonzero variable coefficients, each in $\{\pm 1/2,\pm1,\pm2\}$. This restriction excludes the alternative mapping for $B=10$ in Section~1.

When a reference bound is missing, we try to infer it by optimizing the coordinate over the LP relaxation. We also use this step to complete missing candidate bounds. For integer variables, we tighten bounds using the possible values of each expression. For example, $2x+4y\le 7$ implies $2x+4y\le 6$ because the left side is even. We may eliminate up to four annotated continuous auxiliaries absent from the objective. These operations affect only the search.

\begin{algorithm}[!htb]
\caption{Finding a verified mapping between two formulations}
\label{alg:discovery}
\begin{algorithmic}[1]
\Require Original formulations $R,C$ and a time limit
\If{one model is provably empty and the other has a feasible point}
  \State \Return inequivalence with the two proofs
\EndIf
\State Form candidate expressions from bounds on working copies of $R,C$
\For{each search stage (direct matching, equality-reduced matching, fallback)}
  \For{each new mapping $M$ within the remaining time}
    \State Skip $M$ if a previous counterexample rules it out
    \State Check both feasible-set inclusions and, if established, the objective relation on $R,C$
    \If{the certificate passes independent checking} \State \Return $M$ and its certificate \EndIf
    \State Save any counterexample for subsequent proposals
  \EndFor
\EndFor
\State \Return \texttt{unknown}
\end{algorithmic}
\end{algorithm}

We use a satisfiability modulo theories (SMT) solver to select one expression per reference variable. For expressions $e_{ij}$, Boolean selectors $z_{ij}$ satisfy $\sum_j z_{ij}=1$, giving $x_i=\sum_j z_{ij}e_{ij}(y)$. The first pass substitutes each selected expression into the reference constraints. For each encoded row, a candidate row must match all coefficients and the constant up to a common scale. Inequalities require a positive scale, and candidate rows can be reused or left unmatched.

The second pass simplifies rows using Gaussian elimination on candidate equalities. For example, $s=u+2v$ allows a bound on $s$ to match a bound on $u+2v$. A reference equality may reduce to an identity, and an inequality to a true constant. Both passes compare objectives when both have nonzero linear parts. The coefficient vectors must be positively proportional or both zero after any simplification.

Z3~\cite{demoura2008z3} proposes up to four assignments per pass, excluding each previous choice. Structural matching requires finite reference intervals of positive width, at most 40 reference variables and at least as many candidate variables, up to 44. We reserve at most one quarter of the total time, capped at 24\,s, for structural matching. The fallback search uses the remaining time to match variable indices and column coefficients, try small permutations, solve linear systems and enumerate sparse expressions. A known feasible candidate point can rule out any later mapping that sends it outside $F_R$~\cite{solarlezama2006cegis}.

\subsection{Equivalence Verification}

For a proposed mapping $M$, we project $y\in F_C,\ x=M(y)$ onto $x$ to obtain the image $P$. We keep the reference constraints out of this projection so that we can test $P\subseteq F_R$ and $F_R\subseteq P$ independently. In Fig.~\ref{fig:overview}, $P=[2,B]$ under $x=u+2v$. At $B=8$, every reference point $x$ has the feasible candidate solution $(u,v,t)=(x,0,x)$. The objectives satisfy $f_R=\tfrac12 f_C-\tfrac52$ throughout this region.

For continuous variables, the checker reconstructs the projection by equality substitution and Fourier--Motzkin elimination~\cite{schrijver1986theory}. For a variable without a defining equality, pairing each lower bound with every upper bound preserves exactly the points with a feasible extension. To prove that $Az\le b$ implies $c^\top z\le d$, it checks rational Farkas multipliers $w\ge0$ satisfying $A^\top w=c$ and $b^\top w\le d$~\cite{farkas1902theorie}. For the reverse direction, every reference point must satisfy the projected inequalities. A reference point violating one of them has no feasible preimage under $M$. A counterexample in either direction must satisfy all constraints of its source model, including integrality.

On finite integer domains, the checker can enumerate all assignments when their combined count is at most 4,096. On pure-integer models, a mapping with an integer matrix, integer inverse and integer shift preserves the integer lattice in both directions. In that case, proving both inclusions over the real relaxations also establishes them on integer points. For one-to-one binary mappings, the checker can split on both values of a variable and verify each branch separately.

In mixed models, we support permutations of integer coordinates with sign changes and integer shifts. Continuous expressions use only continuous variables, so elimination within each corresponding integer assignment preserves every feasible extension.

To recover the objective scale, we substitute the mapping into the reference objective and simplify both objectives using the candidate equalities. We obtain a candidate scale $a$ from corresponding nonzero coefficients and compute $b$ from the constant terms. If both objectives reduce to constants, we can take $a=1$. The checker verifies the identity by comparing coefficients, proving both inequalities or evaluating every feasible assignment. For a refutation, the checker needs evidence that \emph{no} positive scale and shift work for this mapping. Two feasible points suffice if their objectives preserve a tie on only one side or reverse their order. Three feasible points suffice if their objective pairs are noncollinear.

The checker uses exact rational arithmetic on the original models without calling a solver. An accepted equivalence certificate proves Eq.~\eqref{eq:contract} for the proposed mapping. A verified counterexample rules it out, and Algorithm~\ref{alg:discovery} can try another. A feasible point in one model and an infeasibility proof for the other rule out every mapping. Two empty sets satisfy Eq.~\eqref{eq:contract} vacuously, but discovery still requires a certified mapping. An inconclusive check returns \texttt{unknown}.

\section{Experiments}
\subsection{Experimental Setup}

We built 40 LPs and 80 MILPs with 3--24 variables across six families, including blending, production, transportation, assignment, knapsack covering and network flow. Each reference contributed one valid reformulation. We balanced the six transformations in Table~\ref{tab:controlled} by design. Half the pairs used uninformative variable names. For verification, we added one faulty counterpart per reference by excluding a known feasible point under the intended mapping.

EquivaFormulation~\cite{zhai2025equivamap} tests how the search performs on published reformulations. Of 243 reference models, three were unavailable and nine were infeasible or unresolved within two seconds. The remaining 231 yielded 1,328 pairs labeled equivalent and 684 labeled non-equivalent. We repeated discovery after renaming only the candidate variables.

For Bench4Opt~\cite{bench4opt2026dataset}, we collected two LLM formulations for each of 24 previously unused problems with 5--100 reference variables. Two LLMs reviewed the mappings and a third resolved one disagreement. We checked each mapping with Z3 or enumeration. An internal check reproduced all 12 sampled labels, four each for valid mappings, feasible-set discrepancies and objective-only discrepancies. Independent external review remains open.

All five searches used the same verifier. A discovery could use any mapping satisfying Eq.~\eqref{eq:contract} within the time limit. For supplied mappings, a refutation concerns the given correspondence, as in Fig.~\ref{fig:overview}. Index devotes the full time budget to the same fallback search used by \method{}. SOVER and EquivaMap used recorded GPT-OSS-120B proposals verified locally, with response times charged to the budget. We allowed discovery and verification a combined 120\,s per pair on the controlled and Bench4Opt sets and 10\,s on EquivaFormulation. For supplied mappings, the time limit was 30\,s. We ran \method{} and Index with eight workers on a Google Cloud \texttt{c4-highcpu-8} machine.\artifactstatement

\subsection{Mapping Discovery}

Without auxiliary annotations, \method{} certified 60 more reformulations than Index and 53 more than SOVER (Table~\ref{tab:controlled}). Using 10,000 transformation-stratified paired bootstrap samples, \method{} led Index by 50.0 percentage points (95\% interval 43.3--56.7) and SOVER by 44.2 points (35.8--52.5).

\begin{table}[!htb]
\caption{Controlled reformulations certified without auxiliary annotations, with 20 pairs per transformation. SOVER and EquivaMap use the first GPT-OSS-120B run.}
\label{tab:controlled}
\centering\small\setlength{\tabcolsep}{3pt}
\begin{tabularx}{\linewidth}{@{}Yrrrrr@{}}
\toprule
Transformation & ReformMatch & Index & ORSMT & SOVER & EquivaMap\\
\midrule
Index renaming & \textbf{20} & 10 & 0 & 9 & 4\\
Coordinate rescaling & \textbf{19} & 0 & 0 & 2 & 0\\
Continuous projection & 0 & 0 & 0 & \textbf{5} & 2\\
Integer projection & \textbf{19} & 16 & 0 & 15 & 4\\
Objective or row rewrite & \textbf{14} & 1 & 0 & 2 & 0\\
Sparse affine sum & \textbf{15} & 0 & 0 & 1 & 0\\
\midrule
Total & \textbf{87} & 27 & 0 & 34 & 10\\
\bottomrule
\end{tabularx}
\end{table}

Of the 87 reformulations certified by \method{}, 63 were found by direct matching, 21 by matching after equality reduction and three by fallback search. Matching bounds revealed which variables to combine and how to weight them. Rescalings and weighted sums accounted for 34 of the 60 additional certifications over Index. On the 69 pairs whose intended mappings used neither a shift nor an annotated auxiliary, \method{} certified 57, SOVER 14 and Index 11.

Median times over each method's certified pairs were 0.75\,s for \method{} and 3.15\,s for Index. In a second run, SOVER certified 29 pairs and EquivaMap 11. EquivaMap reached its proposal deadline on 96 pairs in the first run and 99 in the second.

On continuous projections, SOVER found five mappings and \method{} found none. Annotating the auxiliary variables let \method{} recover 18 projections, raising its total to 105. Given the mappings, the verifier confirmed all 18 even after we removed the annotations. The difficulty lay in choosing which variables to eliminate.

\begin{table}[!htb]
\caption{Pairs certified on EquivaFormulation (10\,s each) and Bench4Opt (120\,s each). The sample comprises 48 of the 1,328 pairs labeled equivalent. ORSMT uses given names (earlier 10\,s shared-verifier batch on EquivaFormulation). LLM baselines ran on the sample and Bench4Opt only (first run).}
\label{tab:external}
\centering\small\setlength{\tabcolsep}{4pt}
\begin{tabularx}{\linewidth}{@{}Yrr@{\hspace{13pt}}rr@{\hspace{13pt}}r@{}}
\toprule
 & \multicolumn{2}{c}{EquivaFormulation} & \multicolumn{2}{c}{Sample} & Bench4Opt\\
\cmidrule(lr){2-3}\cmidrule(lr){4-5}\cmidrule(l){6-6}
Search & Original & Renamed & Original & Renamed & 48 outputs\\
\midrule
ReformMatch & \textbf{788} & \textbf{785} & 28 & 28 & 21\\
Index & 786 & 780 & 28 & 28 & 21\\
ORSMT & 779 & 3 & 28 & 0 & 2\\
SOVER & --- & --- & \textbf{31} & 29 & 20\\
EquivaMap & --- & --- & 26 & \textbf{30} & 21\\
\bottomrule
\end{tabularx}
\end{table}

On EquivaFormulation, \method{} certified every pair found by Index (Table~\ref{tab:external}). Direct matching added two linear substitutions in both naming conditions. With renamed variables, the second pass also recovered two objective reformulations and one slack-variable reformulation. Index timed out on all five.

In instance 22, the reference variables $s$ and $j$ lacked explicit upper bounds, but the constraints implied $s\le8$, $j\le6$ and $s+j\le12$. In the candidate, the first two bounds applied to $s_1+s_2$ and $j_1+j_2$. Substituting $s=s_1+s_2$ and $j=j_1+j_2$ also matched the joint constraint and the objective, even after renaming. Of 198 linear substitutions, \method{} certified three and Index one in each condition.

Inferring bounds increased the number of pairs eligible for matching from 27 to 581. On 428 other pairs the LP relaxation remained unbounded. After excluding one infeasible candidate, \method{} certified 451 of 580 pairs per condition, 443 by matching and eight by fallback. Index certified 449 with original names and 446 after renaming. On eligible pairs that both searches certified, matching increased median time from 37 to 82\,ms with original names. After renaming, both medians were near 80\,ms.

The 48-pair sample included four LPs and four MILPs per transformation. In each condition, matching certified 19 of 26 eligible pairs and fallback added nine, giving the same 28 as Index. SOVER led with original names, finding four linear substitutions that both deterministic searches missed. After renaming, EquivaMap certified all eight rescalings compared with four for \method{}.

Of 684 pairs labeled non-equivalent, \method{} certified 23 redundant constraint deletions. Z3 confirmed all 23 with original names. None of the 460 unrelated or feasibility-only pairs received a certificate of equivalence. In ten cases, a feasible reference point and an infeasibility proof for the candidate ruled out every mapping, leaving 651 cases unresolved. Six rescalings labeled equivalent also had infeasible candidates at the recorded precision.

On Bench4Opt, \method{} and Index certified the same 21 outputs. Matching certified six of the 22 eligible outputs and fallback added 15. ORSMT groups variables by bracketed indices. Converting names such as \texttt{x\_0} and \texttt{x0} to \texttt{x[0]} on both sides raised its count from two to 21. The same change yielded no complete mapping on the controlled pairs.

\subsection{Equivalence Verification}

On 27 Bench4Opt outputs, all five searches failed to find a verified mapping. With supplied mappings, we paired ORSMT's Z3 feasible-set check with the affine objective check from \method{}. This combination and \method{} confirmed the same 21 mappings and refuted the other 27 (Table~\ref{tab:verification}).

\begin{table}[!htb]
\caption{Verification of supplied mappings within 30\,s. Our earlier verifiers used linear programming after substitution (Basic Checker) or projection without binary splitting or the additional LP checks (Base). Open denotes unresolved mappings.}
\label{tab:verification}
\centering\small\setlength{\tabcolsep}{3.5pt}
\begin{tabularx}{\linewidth}{@{}Yrrrrrr@{}}
\toprule
 & \multicolumn{3}{c}{Controlled (240)} & \multicolumn{3}{c}{Bench4Opt (48)}\\
\cmidrule(lr){2-4}\cmidrule(l){5-7}
Verifier & Valid\,$\uparrow$ & Refuted\,$\uparrow$ & Open\,$\downarrow$ & Valid\,$\uparrow$ & Refuted\,$\uparrow$ & Open\,$\downarrow$\\
\midrule
Basic Checker & 60 & 80 & 100 & 18 & 23 & 7\\
Base & 110 & 120 & 10 & 21 & 7 & 20\\
ReformMatch & 114 & 120 & 6 & 21 & 27 & 0\\
ORSMT + affine check & \textbf{117} & 118 & \textbf{5} & 21 & 27 & 0\\
\bottomrule
\end{tabularx}
\end{table}

Nine of the 27 refutations revealed modeling errors. Among the 23 feasible-set discrepancies, five involved structural errors and two combined small constraint changes with incorrect objective coefficients. Two of the four objective-only discrepancies also involved incorrect coefficients. The remaining 18 cases (16 feasible-set and two objective-only) showed relative differences below $4.7\times10^{-16}$, consistent with rounding. Whether these differences matter in practice depends on the application's tolerance.

EquivaMap's optimum check accepted 12 of these 18 outputs and all four with incorrect objective coefficients. In one case, increasing the coefficient of $x_0$ from 3,851.82 to 3,859.84 preserved the optimal decision but raised its value from 39,246.66 to 39,328.40. EquivaMap rejected three of the five outputs with structural constraint errors and left two unresolved.

Base confirmed three more Bench4Opt mappings than Basic Checker but missed 16 refutations (14 feasible-set and two objective-only).

We extended the LP checks after examining four unresolved outputs from two Bench4Opt problems. The extension exposed two structural errors and two small numerical differences, raising coverage from 44 to 48. Both versions decided all 36 simplex pairs. On 36 pairs with nearly redundant constraints, coverage rose from 19 to 36 on an idle machine and to 34 under load.

In a separate test of objective equivalence on 72 pairs, \method{} and ORSMT with the affine check agreed on every verdict. Both refuted 12 mappings between integer programs that ORSMT's order check accepted. These mappings preserved rankings but violated the objective condition in Eq.~\eqref{eq:contract}.

On the controlled set, \method{} decided 234 cases and ORSMT with the affine check decided 235. \method{} refuted all 120 faulty mappings, including two on which ORSMT timed out. By reasoning over integers, ORSMT confirmed three more valid mappings. In all six cases left open by \method{}, the real relaxation admitted a nonintegral counterexample. The checker replayed all 234 controlled and 48 Bench4Opt verdicts for \method{} without a solver.

\subsection{Ablation Study}

\begin{table}[!htb]
\caption{Ablation study on 120 controlled pairs with auxiliary annotations.}
\label{tab:ablation}
\centering\small
\begin{tabularx}{0.90\linewidth}{@{}Yr@{\hspace{19pt}}r@{}}
\toprule
Search configuration & Certified pairs\,$\uparrow$ & Net change\\
\midrule
ReformMatch & \textbf{105} & ---\\
\midrule
Without equality reduction & 83 & $-22$\\
Without auxiliary elimination & 86 & $-19$\\
Without integer bound tightening & 98 & $-7$\\
Without structural matching (Index) & 27 & $-78$\\
\bottomrule
\end{tabularx}
\end{table}

Equality reduction exposed matches in seven rescalings, five rewrites, four continuous projections, four sparse sums and two renamings (Table~\ref{tab:ablation}). Without auxiliary elimination, the search missed all 18 previously certified continuous projections. A timeout on one sparse sum explains the drop from 87 in Table~\ref{tab:controlled} to 86 here. Tightening integer bounds added eight certifications but lost one.

\section{Conclusion}

Matching constraints helped most on controlled rescalings and weighted sums. On EquivaFormulation, matching preceded fallback and added two pairs over Index with original names and five after renaming. On Bench4Opt, exact checks exposed objective errors that preserved the optimal decision. Matching supports up to 40 reference variables. Identifying auxiliaries automatically could improve discovery on continuous projections.

\reformmatchcredits

\end{document}